\documentclass[11pt,a4paper,reqno]{amsart}
\usepackage[margin=27mm]{geometry}
\usepackage{graphicx,booktabs,amssymb}
\usepackage[hidelinks]{hyperref}
\newtheorem{theorem}{Theorem}
\newtheorem{proposition}{Proposition}
\newtheorem{corollary}{Corollary}
\theoremstyle{definition}
\newtheorem*{definition}{Definition}
\DeclareMathOperator{\Res}{Res}
\DeclareMathOperator{\lc}{lc}
\DeclareMathOperator{\ev}{ev}

\newcommand{\Q}{\mathbb Q}
\newcommand{\A}{\mathbb A}
\newcommand{\F}{\mathbb F}
\newcommand{\rms}[1]{\lVert #1\rVert_{\chi}}
\newcommand{\kap}{\kappa}
\newcommand{\vf}{\varphi}
\newcommand{\dd}{\,\mathrm d}
\title[Axis rigidity of quasi-axisymmetric equilibria]{Local nonlinear rigidity of quasi-axisymmetric magnetohydrostatic equilibria near a circular axis}
\newcommand{\fudanaffiliation}{College of Future Information and Technology, Fudan University, Shanghai, China}
\newcommand{\westlakeaffiliation}{School of Engineering, Westlake University, Hangzhou, China}
\author[X. Dai]{Xinan Dai\textsuperscript{\(\ddagger\)}}
\address[Xinan Dai]{\fudanaffiliation}
\email{xndai23@m.fudan.edu.cn}
\author[H. Zhang]{Hanxiao Zhang\textsuperscript{*}}
\address[Hanxiao Zhang]{\westlakeaffiliation}
\email{zhanghanxiao@westlake.edu.cn}
\author[T. Wu]{Tailin Wu\textsuperscript{*}}
\address[Tailin Wu]{\westlakeaffiliation}
\email{wutailin@westlake.edu.cn}
\thanks{\textsuperscript{\(\ddagger\)}\enspace Xinan Dai contributed to this work during his internship at Westlake University.}
\thanks{\textsuperscript{*}\enspace Hanxiao Zhang and Tailin Wu are corresponding authors.}
\hypersetup{pdfauthor={Xinan Dai, Hanxiao Zhang, Tailin Wu},
  pdftitle={Local nonlinear rigidity of quasi-axisymmetric magnetohydrostatic equilibria near a circular axis}}
\date{}
\subjclass[2020]{76W05, 35Q35, 35B32, 13P15}
\keywords{magnetohydrostatics, quasi-axisymmetry, Garren--Boozer conjecture,
near-axis expansion, local rigidity, polynomial resultants}
\begin{document}
\raggedbottom
\begin{abstract}
The Garren--Boozer conjecture asserts that exact quasisymmetry throughout a
toroidal volume forces a magnetohydrostatic equilibrium with scalar pressure
to be axisymmetric. For quasi-axisymmetric families, we derive local obstructions to deforming a
circular magnetic axis from the transverse Taylor coefficients of field
strength through degree three.
On an outward-decreasing pressure branch, we determine which values of the
field-strength coefficients admit a first-order resonance for each toroidal
mode \(|m|\ge 2\). Every first-order resonant
displacement is obstructed at second order in mode \(2m\) of the
quasi-axisymmetry equations. For a tangent that preserves cubic
quasi-axisymmetry, the cubic jet equations give a sharp lower bound on
the poloidal root-mean-square variation at that frequency. This quadratic
cost is least at \(m=2\), the two-period fundamental. For a single resonant
axis tangent, the same constants bound the total centered cubic variation
under quasi-axisymmetry through degree two. In a strict toroidal vacuum,
the cost is already linear, with sharp bounds attained by local harmonic
potentials. Varying ten circular-axis parameters, we construct a
single Zariski-open dense set on which every non-rigid resonant mode is
obstructed at \(2m\). The proofs apply to exact equilibrium families admitting
a regular Boozer disk chart and require only finitely many derivatives on
the axis, without assuming convergence of a radial power series. A companion
Lean 4 development verifies the principal finite-jet and rigidity results.
\end{abstract}
\maketitle
\section{Introduction}

Magnetic surfaces constrain the direction of a magnetic field, while
quasisymmetry also constrains its magnitude. In Boozer angles a continuous
angular shift then leaves the field strength invariant. Rodr\'iguez, Helander
and Bhattacharjee derived the corresponding conserved momentum for the
leading-order guiding-center dynamics \cite{RodriguezHelanderBhattacharjee2020}. This
invariant constrains the radial excursions of collisionless particles in a
three-dimensional toroidal field.
Grad asked under what conditions a toroidal plasma with nested magnetic
surfaces can be in equilibrium \cite{Grad1967}. G\'omez-Serrano, Liehr and
Taylor constructed smooth magnetohydrostatic equilibria with cyclic Euclidean
symmetry whose fields vanish precisely on a circular axis
\cite{GomezSerranoLiehrTaylor2026}. Landreman gave explicit analytic
three-dimensional equilibria with nested surfaces, including a family with
magnetic shear \cite{Landreman2026}. These counterexamples to Grad's
conjecture exhibit the freedom of three-dimensional equilibria with scalar
pressure and nested surfaces. On the quasi-axisymmetric branches studied here, the field is nonzero on a
circular axis and force balance imposes local nonlinear rigidity by obstructing
a non-rigid axis displacement at first or second order.

Garren and Boozer prescribed the field strength in magnetic coordinates
and solved for the surfaces around the axis \cite{GarrenBoozer1991Field}.
Imposing a continuous symmetry on the prescribed field strength leaves more
equations than free functions at higher order \cite{GarrenBoozer1991QS}.
This third-order overdetermination motivated the Garren--Boozer conjecture
that a magnetohydrostatic equilibrium with scalar pressure and exact
quasisymmetry throughout a toroidal volume must be axisymmetric.
The global conjecture remains open at finite radius, while near a circular
axis we prove local nonlinear rigidity for quasi-axisymmetric families and
obtain sharp bounds on symmetry breaking.
Jorge, Sengupta and Landreman recovered the excess at third order for vacuum
fields by expanding in physical coordinates \cite[Sec.~3.4]{JorgeSenguptaLandreman2020}. While
equation counts identify the order at which overdetermination appears,
deciding which axes survive requires the explicit compatibility coefficients.
Force balance is decisive: without imposing scalar-pressure equilibrium,
Rodr\'iguez, Sengupta and Bhattacharjee constructed fields to arbitrary formal
order while preserving weak quasisymmetry, a symmetry of guiding-center
motion \cite{RodriguezSenguptaBhattacharjee2022}.
We retain the force balance for scalar pressure throughout.

Two numerical results sharpen this question. Landreman and Sengupta found
examples in which the departure from quasisymmetry scales as the cube of
inverse aspect ratio \cite{LandremanSengupta2019}. Landreman and Paul found
a vacuum configuration of aspect ratio six and mean field one tesla with
symmetry-breaking Fourier amplitudes of about \(50\,\mu{\rm T}\) or less
\cite{LandremanPaul2022}. At this level of accuracy the physical question is how to distinguish the
residual of a finite-resolution optimization from the part that scalar-pressure
force balance requires near the axis. Plunk studied another limit, perturbing
an axisymmetric equilibrium with pressure and current while imposing
quasi-axisymmetry on one specified flux surface \cite{Plunk2020}.
Here the symmetry condition holds throughout a tube, so its transverse
derivatives at the axis enter as well. We independently vary the radius
and the displacement of the axis. At a circular axis the linearized
equations separate by toroidal Fourier mode. The square of a single
mode forces a response at twice its frequency, where a second change of
the axis supplies two free amplitudes. We identify the resonant displacements
and compute the minimum field-strength variation forced at twice their
frequency when the first variation preserves cubic quasi-axisymmetry.

Reconstruction at positive radius from high-order vacuum data is ill-posed
in the norms of Ruth, Jorge and Bindel \cite[Thm.~3.6]{RuthJorgeBindel2025}.
Proposition~\ref{prop:bridge} differentiates an existing equilibrium in
its regular \(C^4\) Boozer disk chart, so the obstruction follows from a
finite jet without assuming radial convergence.

Section~\ref{sec:bridge} derives the compatibility equations in
Proposition~\ref{prop:bridge}. On the pressure branch, Section~\ref{sec:pressure}
uses these conditions to identify all first-order resonances, compute the
sharp cost at twice the resonant frequency (Theorem~\ref{th:press}), and
bound the total cubic variation (Corollary~\ref{cor:pressure-total}).
Section~\ref{sec:vac} quantifies the linearized vacuum rigidity of Plunk and Helander \cite{PlunkHelander2018} near the circular axis, obtaining sharp, attainable first-order bounds on the quadratic and cubic field-strength jets (Theorem~\ref{th:vac}).
Section~\ref{sec:generic} constructs a single Zariski-open dense set
\(U\subset\A^{10}_{\Q}\) before choosing \(m\), avoiding the countable
intersection of mode-dependent open sets that a Baire-category argument would
give (Theorem~\ref{th:generic}). Section~\ref{sec:discussion} discusses the implications for stellarator
optimization and the questions that remain at finite radius.
Appendix~\ref{app:audit} gives the reductions of the resultants and
matrices over finite fields, and Appendix~\ref{app:frozen} specifies the
three numerical examples.

\section{Setup, main results, and compatibility equations}\label{sec:bridge}

\begin{definition}[Boozer disk coordinates and circular-axis parameters]
Write \(\psi\) for the toroidal flux divided by \(2\pi\), and
\(\theta,\vf\) for the poloidal and toroidal Boozer angles. A field line
has slope \(\dd\theta/\dd\vf=\iota(\psi)\), the rotational transform.
Quasisymmetry with integer helicity \(N\) means that the field strength
\(b=|\mathbf B|\) depends on the angles through \(\chi=\theta-N\vf\).
Throughout the paper \(N=0\), the case of quasi-axisymmetry.
The reference axis is a unit circle. Choose the positive orientations and
normalize the strength \(B_0\) and the arclength per unit toroidal angle \(L\)
to one on this circle. Put \(r=(2\psi/B_0)^{1/2}\), \(u=r\cos\chi\),
\(v=r\sin\chi\), and \(q=u^2+v^2\). These Cartesian coordinates on the
transverse disk remain regular at \(r=0\). At the reference circle fix the
poloidal phase by writing \(b_1=B_0au\), \(a=\bar\eta\ne0\). On the pressure
branch use this convention along the family, with \(B_0\) the on-axis strength.
The coefficient \(\sigma\) controls the tilt of the leading elliptical
cross-section in the Frenet frame. Its value on the reference circle is zero.
Denote the quadratic and cubic field-strength coefficients, in order of increasing
power of \(v\), by
\begin{equation}\label{eq:strength-coeff}
 (B_{20}+c,\,2s,\,B_{20}-c),\qquad (b_{30},\,j,\,t,\,l).
\end{equation}
Here \(c=B_{2c},\,s=B_{2s},\,t=b_{32},\,j=b_{31},\,l=b_{33}\).
The scalar pressure is \(p(\psi)\). Write \(I(\psi)\) and \(G_{\rm cov}(\psi)\)
for the poloidal and toroidal covariant components of \(\mathbf B\) and
\(\beta\) for the coefficient of \(\dd\psi\) in its covariant one-form.
The subscripts 2 and 4 on a flux profile refer to its coefficients of
\(q\) and \(q^2\). In particular, \(\iota=\iota_0+\iota_2q+o(q)\);
write \(w=\iota_0-N\). On the regular pressure branch \(w\ne0\) we use
the periodic particular solution for \(\beta\) through degree two,
with zero flux mean. At the reference we impose zero poloidal mean
on each small circle at \(\vf=0\).
\end{definition}

The integer \(m\) indexes the toroidal Fourier factor \(e^{im\vf}\).
We write \((F,G)\) for the radial and vertical amplitudes of the axis,
taking the positive Fourier coefficient when \(m>0\). We identify displacements that differ by a reparametrization or a Euclidean motion and allow
axisymmetric variations of the background parameters. The poloidal root-mean-square (RMS) norm of a
homogeneous meridional polynomial is defined by
\begin{equation}\label{eq:poloidal-norm}
 \rms{h}^2=\frac{1}{2\pi}\int_0^{2\pi}|h(\cos\chi,\sin\chi)|^2\dd\chi .
\end{equation}
Here \(r\) measures flux radius and \(\delta\) measures axis displacement.
A first-order resonance at mode \(m\) occurs when the linearized compatibility
equations at the circular axis admit a nonzero displacement, and
the complex line spanned by such a displacement specifies its polarization.
A mixed tangent combines displacements at distinct positive toroidal modes
with their complex conjugates.

\subsection*{Regularity of the family}

Consider an equilibrium family on a common solid tube whose closed axis is
surrounded by a regular foliation of flux surfaces. Assume spatially \(C^4\) physical fields,
\(\nabla\cdot\mathbf B=0\) and
\((\nabla\times\mathbf B)\times\mathbf B=\nabla p\) in units \(\mu_0=1\).
Specifically, use an oriented disk embedding \(\mathbf x(u,v,\vf)\) with
nonsingular Jacobian through the axis. Require \(\mathbf x\) and the pulled-back
field strength to depend \(C^2\) on the family parameter in the spatial \(C^4\)
norm in the stated phase convention.
Assume a \(C^2\) disk representative of the radial covariant coefficient
\(\beta\) in the same parameter sense, \(I,G_{\rm cov},p\in C^2(\psi)\) and
\(\iota\in C^1(\psi)\) with the corresponding parameter derivatives.
The curvature is positive and the Frenet frame is periodic.
In applying the pressure results to equilibria, we assume an axisymmetric
reference field with \(G_{\rm cov}(0)>0\) and reference strength independent
of \(\vf\) on the Boozer disk.
Burby, Duignan and Meiss construct smooth Boozer coordinates for an
individual smooth integrable equilibrium near a nondegenerate elliptic
magnetic axis \cite[Thm.~2.3]{BurbyDuignanMeiss2021}. Because our chart
varies along the family, we assume the above parameter regularity directly
as a hypothesis (including on the vacuum branch).

\begin{proposition}[Reduction to radial jets]\label{prop:bridge}
Let a twice differentiable family of nonvanishing exact quasi-axisymmetric
magnetohydrostatic equilibria on a common tube reduce to an axisymmetric
equilibrium at the reference circle. Assume the regularity of the Boozer
chart and flux profiles just stated. The transverse Taylor coefficients
satisfy the identities obtained from \eqref{eq:raw} through cubic order in
field strength. Differentiating these identities in the family parameter gives
the first- and second-variation equations. On the regular pressure branch,
with \(w\ne0\) and the prescribed solution for \(\beta\), elimination gives
\eqref{eq:ric}--\eqref{eq:closure}. In the strict toroidal vacuum limit \(w=0\),
Section~\ref{sec:vac} derives the axis constraint directly from the vacuum
equations.
\end{proposition}

\begin{theorem}[Outward-decreasing pressure branch]\label{th:press}
Fix \(a=1,\ p_2=-1/7,\ I_2=1/3\) and \(I_4=p_4=s=j=l=0\).
Allow arbitrary real \(c,t\) and determine the remaining three background constants
\(B_{20},b_{30},\iota_2\) by \eqref{eq:base}. For each \(2\le |m|\le6\) there are two simple real
first-order resonances in this family, and for each \(|m|\ge7\) there are
four. Each has a one-dimensional complex kernel. Every nonzero kernel
polarization is obstructed at second order in the cubic quasi-axisymmetry
equations at toroidal frequency \(2m\). Any twice differentiable family
satisfying these compatibility equations, including one with a mixed
tangent, has zero first non-rigid, non-axisymmetric axis displacement.
By Proposition~\ref{prop:bridge}, this applies to exact quasi-axisymmetric
equilibrium families with the stated regularity.

For the quantitative statement, keep the field-strength terms through
radial degree two quasi-axisymmetric along the family. Take a single
resonant axis tangent and require that the first parameter variation of
the radial cubic strength term also be quasi-axisymmetric, at fixed Boozer
labels. Allow all four cubic strength coefficients and both second-order
axis corrections in mode \(+2m\), with \(m>0\) and negative harmonics
given by conjugation. The least poloidal RMS of the coefficient of
\(\delta^2 r^3 e^{2im\vf}\) in the cubic jet equations is denoted by \(C_F\)
for unit radial amplitude and \(C_{\rm unit}\) for unit displacement norm.
The coefficient of \(\delta^2\) is half the second parameter derivative.
Each bound applies to any exact equilibrium family with these data and
is attained in the cubic jet equations for this harmonic. Over all modes and all their
real resonances these minima satisfy
\begin{equation}\label{eq:pressure-minima}
\begin{aligned}
 115.547260 &<\min C_F<115.547261 && (F=1),\\
 24.669679 &<\min C_{\rm unit}<24.669680 && (|F|^2+|G|^2=1).
\end{aligned}
\end{equation}
The two minima occur on different \(m=2\) resonances. For \(|m|\ge3\)
one has \(C_F\ge C_{\rm unit}>116\).
\end{theorem}

\begin{corollary}[Total cubic variation]\label{cor:pressure-total}
For a regular equilibrium family with the pressure-branch data of
Theorem~\ref{th:press}, keep the strength quasi-axisymmetric through
radial degree two. Take a single non-rigid mode \(m\ge2\) whose coefficient
\((F,G)\ne(0,0)\) at \(+m\) lies on the first-order resonance line.
The first variation of the cubic strength is unrestricted.
Write \(b_3(\delta;\chi,\vf)\) for the coefficient of \(r^3\) in the
strength at fixed Boozer labels. With both angular measures normalized
to mass one, set
\[
 E_+(\delta)=2^{-1/2}
 \big\|b_3(\delta)-\langle b_3(\delta)\rangle_\vf\big\|_{L^2(\chi,\vf)} ,
\]
where the mean is taken in \(\vf\) at fixed \(\chi\). Then
\begin{equation}\label{eq:pressure-total}
 \liminf_{\substack{\delta\to0\\\delta\ne0}}\frac{E_+(\delta)}{\delta^2}
 \ \ge\ |F|^2 C_F=(|F|^2+|G|^2)C_{\rm unit}.
\end{equation}
\end{corollary}

\begin{theorem}[Toroidal vacuum]\label{th:vac}
Let the base be \(\mathbf B=\mathbf e_\phi/R\) in cylindrical coordinates
and let the family be current free, with constant pressure. Set \(x=m^2\),
\(|m|\ge2\). Take the \(m\)-th toroidal Fourier coefficient of the first
variation of field strength at fixed magnetic labels. Let \(g_n\) be its
homogeneous term of degree \(n\) in the reference meridional coordinates
\((R-1,Z)\). If \(g_0=g_1=0\),
then
\begin{align}
 \rms{g_2}&\ge(x-1)|F|/2,\qquad
 \rms{g_3}\ge x(x-1)|G|/\sqrt{32}\quad\text{if }g_2=0,\label{eq:single}\\
 \rms{g_2}^2+\rms{g_3}^2
 &\ge (x-1)^2\left(\frac{4x^2+28x+83}{136}|F|^2
                         +\frac{x^2}{34}|G|^2\right).\label{eq:joint}
\end{align}
The constants are attained by the jets of local harmonic potentials in the
circular meridional metric. In particular, exact quasi-axisymmetry through
degree three forces \(F=G=0\) at first order.
\end{theorem}

\begin{theorem}[Uniform rigidity on a Zariski-open set]\label{th:generic}\leavevmode\newline
In \(X=\A^{10}_{\Q}\) with coordinates
\((p_2,I_2,a,c,t,I_4,p_4,s,j,l)\), there exists a single Zariski-open
dense subset \(U\) with the following property. For each real point of \(U\)
with the specified regular circular background and for every integer
\(|m|\ge2\), a first-order non-rigid kernel, if present, is obstructed
at \(2m\) at second order. The same axis-displacement conclusion as in
Theorem~\ref{th:press} holds for mixed tangents. On the symmetric slice
\(s=j=l=0\), the induced open set is dense in \(\A^7\) and contains
real first-order resonances. The three charts for \(U\) are specified by
\eqref{eq:chart}, \eqref{eq:charts} and the nonvanishing conditions
at \eqref{eq:multiplication-norm}.
\end{theorem}

On each of the three charts, the determinant of a multiplication map in a
finite-dimensional quotient algebra tests all resonant frequencies at once.

\subsection*{Compatibility conditions in the transverse disk}

\begin{proof}[Proof of Proposition~\ref{prop:bridge}]
Let \(e_i=\partial_i\mathbf x\) be the coordinate tangent vectors, and let
\(D=e_\vf+(\iota-N)(-v e_u+u e_v)\) be the tangent to a magnetic field
line parametrized by the Boozer toroidal angle. Set \(H=G_{\rm cov}+\iota I\) and
\(T=H/b^2\). The contravariant and covariant Boozer representations
\cite[Eqs.~(2.4)--(2.5)]{Plunk2020} fix the magnetic flux and the
covariant angular components. In disk coordinates the corresponding
vector field, its Euclidean dual one-form and its flux two-form are
\begin{equation}\label{eq:boozer-forms}
 \mathbf B=D/T,\qquad \mathbf B^\flat=I\dd\theta+G_{\rm cov}\dd\vf+\beta\dd\psi,
 \qquad \iota_{\mathbf B}\dd V=\dd\psi\wedge(\dd\theta-\iota\dd\vf).
\end{equation}
Here \(\dd V\) is Euclidean volume and \(\iota_{\mathbf B}\) denotes
contraction with \(\mathbf B\). Because
\(\dd\psi\wedge\dd\chi=B_0\dd u\wedge\dd v\), the flux form fixes the
disk Jacobian. Evaluating \(\mathbf B^\flat\) on \(D,e_u,e_v\) gives the
metric equation and the two transverse covariant equations, respectively.
Force balance gives the magnetic differential equation for \(\beta\)
through \(\iota_{\mathbf B}\dd\mathbf B^\flat=\dd p\).
Write these five residuals in the same order as
\begin{equation}\label{eq:raw}
\begin{aligned}
 J&=(e_u\times e_v)\cdot e_\vf-B_0T=0,&
 S&=D\cdot D-(H/b)^2=0,\\
 A&=D\cdot e_u-T(B_0\beta u-Iv/q)=0,&
 C&=D\cdot e_v-T(B_0\beta v+Iu/q)=0,\\
 M&=(\partial_\vf+(\iota-N)\partial_\chi)\beta
          -\partial_\psi G_{\rm cov}-\iota I_\psi-p_\psi T=0 .
\end{aligned}
\end{equation}
Regularity gives \(I(0)=0\). Since \(\psi=B_0q/2\ge0\), the one-sided
Peano expansion \(I=I_\psi(0)\psi+I_{\psi\psi}(0)\psi^2/2+o(\psi^2)\)
gives \(I/q=I_2+I_4q+o(q)\). Its products with \(u,v\) therefore have
the stated coefficients through degree three even with only \(C^2\)
profile regularity.
Resolve \(\mathbf x-\mathbf x_{\rm axis}\) into its Frenet normal, binormal
and tangent components \((X,Y,Z)\). With \(L=\dd\ell/\dd\vf\) the axis
speed, \(\kap\) its curvature and \(\tau\) its torsion, the Frenet equations give
\begin{equation}\label{eq:frenet-frame}
\begin{aligned}
 e_i&=(X_i,Y_i,Z_i)\quad(i=u,v),\\
 e_\vf&=(X_\vf-L\tau Y+L\kap Z,\ Y_\vf+L\tau X,\ L+Z_\vf-L\kap X).
\end{aligned}
\end{equation}
For a residual \(\mathcal R\), let \(\mathcal R_n\) denote its homogeneous Taylor term
of degree \(n\) in \(u,v\), and \(\mathcal R_{\le n}\) the sum through degree \(n\).
At fixed \(\delta\), transverse differentiation of \eqref{eq:raw} gives
\(J_{\le2},S_{\le3},A_{\le3},C_{\le3}\) and \(M_{\le2}\).
For the toroidal derivative in \(M_{\le2}\), test against a smooth periodic
function of \(\vf\) and integrate by parts before taking the transverse
derivatives. Two transverse derivatives of \(\beta\) then suffice.
The flux derivatives in \(M\) bring \(G_{{\rm cov},4},I_4,p_4\) into the quadratic
equation. At the normalized circle the angular mean of \(M\) fixes
\begin{equation}\label{eq:circle-flux-profiles}
 G_{{\rm cov},2}=-w I_2-p_2,\qquad
 G_{{\rm cov},4}=-I_2\iota_2/2-3a^2p_2/4+B_{20}p_2-w I_4-p_4+p_2^2/2 .
\end{equation}
The residual identities hold without symmetry of the perturbed strength.
On the pressure branch, quasi-axisymmetry through degree two makes the
forcing for \(\beta\) independent of \(\vf\) through that degree.
Since \(\partial_\chi\beta_0=0\), the multiplier on the retained harmonics
\(e^{i(n\vf+\ell\chi)}\) is \(i(n+\ell w)\), with \(|\ell|\le2\).
Thus for \(w,2w\notin\mathbb Z\) the prescribed mean fixes a unique
quadratic Taylor jet of \(\beta\). At resonance we set the additional
homogeneous coefficients in this jet to zero for each family member.

With the pressure equation solved, the other four rows of \eqref{eq:raw}
determine the transverse geometry degree by degree. Let
\(a_1=a/\kap,\ b_1^\perp=\sigma/a_1,\ c_1=1/a_1\); the first-order shape is
\((a_1u,b_1^\perp u+c_1v,0)\). At this order the section tilt obeys the
periodic Riccati equation of the near-axis construction
\cite[Sec.~2]{LandremanSengupta2019}. With our orientations, the
constant part of the transverse curl \(\partial_u C-\partial_v A\) gives
\begin{equation}\label{eq:ric}
 \sigma'+w(1+\sigma^2+a_1^4)-2La_1^2(I_2/B_0-\tau)=0 .
\end{equation}
At each radial degree \(n=2,3\), first insert the shape through degree
\(n-1\). The radial covariant equation, metric equation and Jacobian
equation then successively determine
\begin{equation}\label{eq:shape-recursion}
  Z_n=-[uA_{n-1}+vC_{n-1}]/(nL),\qquad
  X_n=S_n/(2L^2\kap),\qquad
  \partial_vY_n=-J_{n-1}/(La_1).
\end{equation}
Update the residual after each assignment. Integrating the last equation
with respect to \(v\) leaves a single coefficient \(h_n(\vf)\) multiplying
\(u^n\). Choose the particular primitive with this coefficient zero.
With this primitive inserted, denote the transverse curl by
\(F_n=\partial_u C_n-\partial_v A_n\) and its monomial coefficients by
\(F_{ij}\), \(i+j=n-1\). Since \(\partial_v(h_nu^n)=0\) and
\(\partial_\chi(h_nu^n)=-nh_nu^{n-1}v\), restoring this term in \(Y_n\)
changes the coefficient of \(u^{n-2}v\) by \(-n(n-1)c_1wh_n\) and the
coefficient of \(u^{n-1}\) by the differential expression in the second
row below. At \(n=3\) these two monomials are \(uv\) and \(u^2\), so the
coefficient of \(v^2\) remains \(F_{0,2}\) for every choice of \(h_3\)
and gives an independent closure condition.
\begin{equation}\label{eq:closure}
\begin{aligned}
 h_n&=\frac{F_{n-2,1}}{n(n-1)c_1 w},\\
 E_{n,d}&=F_{n-1,0}
     +n\big[c_1 h_n'+(2b_1^\perp w-c_1')h_n\big]=0,\\
 E_{3,a}&=F_{0,2}=0\quad(n=3).
\end{aligned}
\end{equation}
Write \(E_2=E_{2,d}, E_d=E_{3,d}, E_a=E_{3,a}\). Primes in
\eqref{eq:ric} and \eqref{eq:closure} denote differentiation in \(\vf\).
The second-order stage
has nine new shape functions and ten coefficient equations. The cubic stage
has twelve functions and fourteen equations. Although the cubic covariant
rows contain \(L(\partial_u Z_4,\partial_v Z_4)\), the curl annihilates this
gradient. Conversely, when the curl vanishes, homogeneity gives the
primitive \((uA_3+vC_3)/4\) for the remaining cubic pair, which can be
absorbed in \(LZ_4\). The retained Jacobian and metric rows depend only on the
transverse shape through degree three. The elimination uses
\(L,\kap,a_1,w\ne0\). For the strict vacuum with \(w=0\),
Section~\ref{sec:vac} starts from the original identities.

At the pressure reference the Boozer shifts act by physical rotations.
Indeed, \(b\) and \(\mathbf B\cdot\nabla b=(\iota/T)\partial_\chi b\)
are invariant under both actions and have independent transverse
differentials \(a\dd u,-wa\dd v\) on the axis. Hence on a smaller tube
\(e_\vf\) is parallel to the rotation generator. The proportionality
factor is constant along each orbit since \(\mathbf B\cdot e_\vf=G_{\rm cov}\)
and the field is axisymmetric. Periodicity makes the factor integral,
so by continuity it equals its axis value one. The reference Frenet
components are therefore independent of \(\vf\).

Extracting coefficients first gives identities holding for each \(\delta\);
their first and second parameter derivatives vanish. At finite regularity take
the Fourier transform of the \emph{triangular} linearized identities, using
periodic weak derivatives before eliminating shape coefficients. At the circle
their coefficients are constant, and each derivative multiplies a Fourier
coefficient by \(d=im\). Sections~\ref{sec:pressure} and~\ref{sec:generic}
show that the first variation of the axis has only finitely many
non-rigid Fourier modes under the respective hypotheses. When the first
cubic strength variation is quasi-axisymmetric, substitution in the
triangular equations gives finite Fourier support for the first
variations of the shape coefficients as well. Products in the second
variation can therefore be computed by finite convolution. This proves
the required Fourier compatibility directly from the transverse Taylor
coefficients and their weak toroidal derivatives.
\end{proof}

\section{Outward-decreasing pressure and sharp lower bounds}\label{sec:pressure}

\begin{proof}[Proof of Theorem~\ref{th:press}]
The free coefficients of the circular family are \(c=B_{2c}\) and \(t=b_{32}\) in the quadratic and cubic terms of
the field strength. The pressure decreases outward since \(p_2=-1/7\).
With \(a=1\) and \(I_2=1/3\), the constant Riccati equation
\eqref{eq:ric} gives \(w=1/3\), so both \(w\) and \(2w\) lie outside
\(\mathbb Z\). Choosing simple rational parameters enables exact arithmetic
over \(\Q\) for the degree-43 and degree-102 resultants below, while
Theorem~\ref{th:generic} treats generic circular-axis parameters.

\smallskip
\noindent\textit{The linear resonance locus.}
Let \(m\) be a toroidal mode with \(|m|\ge2\), \(d=im\), and
\(x=m^2=-d^2\). For the complex Fourier coefficient of the axis
displacement let \(F\) be its outward cylindrical radial component and
\(G\) its vertical component. Denote the curvature and torsion
coefficients by \(k_1,t_1\), respectively. Differentiating the Frenet
curvature and torsion of the displaced unit circle gives
\begin{equation}\label{eq:axis-symbol}
 k_1=(x-1)F,\qquad t_1=d(1-x)G .
\end{equation}
Both multipliers are nonzero. Eliminate the mode of \(\sigma\) by
\eqref{eq:ric}. In the three rows \((E_2,E_d,E_a)\), denote the
response to unit curvature by \(K(d)\) and to unit torsion by \(S(d)\).
The constant parts of \eqref{eq:closure} give
\begin{equation}\label{eq:base}
\begin{aligned}
 B_{20}&=661/252,\\
 b_{30}&=(7056c^2+61992c-1764t+54373)/5292,\\
 \iota_2&=-(5292c^2+8127c+5513)/2646 .
\end{aligned}
\end{equation}
The linearized equations are \(K(d)k_1+S(d)t_1=0\). Their first
row \((A,B)\) is
\begin{equation}\label{eq:pressure-linear-row}
 A=-2(84c-63d^2+79)/21,\qquad B=2(84c+43)/7 .
\end{equation}
When \(B=0\), \(A=-24/7-6x\ne0\). The first row therefore has kernel
spanned by \((B,-A)\). Let \(M_d\) and \(M_a\) be the differential and
algebraic cubic rows applied to this vector. A first-order resonance is
equivalent to \(M_d=M_a=0\). The two equations are affine in \(t\), and their joint solution is \(t=T_-(c,x)\), \(P(c,x)=0\), where
\begin{align}
P={}&448084224c^4+(74680704x+1059754752)c^3 \notag\\
 &+(-18670176x^2+143138016x+866293344)c^2\notag\\
 &+(1555848x^2+72306360x+278609520)c\notag\\
 &+1166886x^3+4244184x^2+6728862x+26094521. \label{eq:poly}
\end{align}
Define \(t_{\rm den}=42336(7x+4)\). The first cubic equation determines \(T_-\) by
\begin{equation}\label{eq:pressure-T}
\begin{aligned}
 -t_{\rm den}T_-={}&5334336c^3+(592704x+9716112)c^2\\
 &+(444528x^2-2870028x+2681196)c+436590x^2-2449167x-997489 .
\end{aligned}
\end{equation}
Indeed, \(\partial_t M_d=-96(7x+4)/7\ne0\), and
\(M_a(c,x,T_-)=P(c,x)/[27783(7x+4)]\). All divisions hold for \(x\ge4\).
Also \(P(-43/84,x)=1134(7x+4)^2(21x-50)\), so \(B\ne0\) at each
integer resonance. The leading coefficient in \(c\) is constant. The
discriminant in \(c\) has exactly one zero on \([4,\infty)\), isolated by
Sturm division in \((239/5,287/6)\), between \(6^2\) and \(7^2\).
Sturm counts at \(x=4,49\) give two and four real roots, respectively.
The number of real roots is constant on each side of the discriminant
zero because the roots are simple there and the constant leading coefficient
prevents escape to infinity at finite \(x\). Thus the count at \(4\)
applies to \(2\le |m|\le6\) and the count at \(49\) to \(|m|\ge7\).
Each root determines one value of \(t\) and one complex polarization line.

\smallskip
\noindent\textit{The forced doubled harmonic.}
Take the positive harmonic \(m>0\). The negative harmonic is its complex
conjugate for a real displacement. With \(e=\delta\exp(im\vf)\), work
modulo \(e^3\), so that \(\partial_\vf e=de\). Use the polynomial
polarization \(\mathbf{v}_1=(k_1,t_1)=d^2(B,-A)\). This nonzero scalar multiple of
the first-order kernel vector removes denominators in the Riccati step.
Substitute \(\kap=1+k_1e+k_2e^2,\ \tau=t_1e+t_2e^2\) and
\(\sigma=\sigma_1e+\sigma_2e^2\) in \eqref{eq:ric}--\eqref{eq:closure}.
Let \(f\) be the coefficient of \(e^2\) in the three compatibility rows
when \(k_2=t_2=0\). For this evaluation
\(\sigma_1=-2t_1/d\) and
\(2d\sigma_2=4k_1t_1-w(\sigma_1^2+4k_1^2)\).
Restoring the free coefficients gives the necessary equation
\begin{equation}\label{eq:pressure-doubling}
  K(2d)k_2+S(2d)t_2=-f,\qquad D=\det[K(2d),S(2d),f].
\end{equation}
The columns are evaluated at \(2d\) because
\(\partial_\vf(e^2)=2de^2\). All products of first-order coefficients
at this frequency are already in \(f\). When \(D\ne0\), no pair \((k_2,t_2)\) solves this equation.

On substituting \(t=T_-\), let \(R(c,x)\) be the remainder in \(c\) of
\(t_{\rm den}^2 D\) modulo \(P\). Its degrees in \(c,x\) are \(3,11\).
Its resultant with \(P\) satisfies
\begin{equation}\label{eq:43}
 \Res_c(P,R)\ \propto\ x^8(7x+4)^{12}H_{23}(x).
\end{equation}
The primitive integer polynomial \(H_{23}\) has no root in \(\F_{17}\)
(Appendix~\ref{app:audit}), hence no integer root. A zero of \(D\) at an
integer resonance would give a common root of \(P\) and \(R\) and force
their resultant to vanish. Thus \(D\ne0\) at every integer resonance. Multiplying the first polarization by any
\(\lambda\ne0\) multiplies \(f\) and \(D\) by \(\lambda^2\).
At fixed \(c,t\), \eqref{eq:poly} is cubic in \(x\)
with leading coefficient \(1166886\). A nonzero mixed tangent has a largest
positive non-rigid frequency \(M\). Only \(M+M\) contributes to the quadratic
forcing at \(2M\), with the square of its nonzero polarization amplitude.
A profile change of mode zero paired with a first-order mode leaves its frequency unchanged. This proves the qualitative
assertions including the case of mixed tangents.

\smallskip
\noindent\textit{The field-strength norm.}
Keep the strength quasi-axisymmetric through degree two and its
first parameter variation quasi-axisymmetric through degree three.
Allow a complex vector \(z=(z_0,\ldots,z_3)^T\) in the \(+2m\) toroidal
coefficient of the cubic strength polynomial,
\(\mathcal B_z(u,v)=\sum_{j=0}^3 z_j u^{3-j}v^j\).
For the field-strength calculation normalize the positive first-order
radial Fourier coefficient to \(F=1\). By \eqref{eq:axis-symbol}, the
curvature input is now \(x-1\). Relative to the polynomial polarization
used in \eqref{eq:pressure-doubling}, the first-order multiplier is
\(\lambda_F=(x-1)/(d^2B)\), so its quadratic forcing is
\(f_F=\lambda_F^2 f\).

Write \(H_bz\) for the change of the three compatibility equations due to
\(\mathcal B_z\). The squared-length and Jacobian equations give
\(\Delta X_3=\mathcal B_z\) and \(\partial_v\Delta Y_3=-\partial_u\mathcal B_z\).
Taking the \(v\)-primitive with zero constant term and applying
\eqref{eq:closure} at frequency \(2m\) gives the entries of \(H_b\).
Let \(W\) be the Gram matrix of the four monomials on the unit poloidal
circle, so that \(\rms{\mathcal B_z}^2=z^*Wz\). The two matrices are
\begin{equation}\label{eq:pressure-response}
H_b=\begin{pmatrix}
0&0&0&0\\
36x-2&-2im&12x-2/3&-6im\\
2&-2im&2/3&-6im
\end{pmatrix},\qquad
16W=\begin{pmatrix}5&0&1&0\\0&1&0&1\\1&0&1&0\\0&1&0&5\end{pmatrix}.
\end{equation}
Let \(\ell=K(2d)\times S(2d)\) be the bilinear cross product,
\(q_b=\ell^TH_b\), and \(D_F=\ell^Tf_F\). Since \(D\ne0\),
the two second-order response columns \(K(2d)\) and \(S(2d)\) are linearly independent. The field-perturbed
version of \eqref{eq:pressure-doubling} has a solution precisely when
\(q_b z=-D_F\). Here \(B(2d)=2(84c+43)/7\ne0\) on the resonance
locus for integer \(m\). Consequently at least one of the last two entries of \(\ell\) is nonzero. The lower two rows of \(H_b\) are independent,
which gives \(q_b\ne0\).
Minimizing \(z^*Wz\) under this single complex linear condition gives
the formulas below, where \(^{*}\) denotes conjugate transpose.
\begin{equation}\label{eq:cost}
 C_F=\frac{|D_F|}{(q_bW^{-1}q_b^*)^{1/2}},\quad
 z_*=-\frac{D_FW^{-1}q_b^*}{q_bW^{-1}q_b^*},\quad
 C_{\rm unit}=\frac{C_F}{1+|G/F|^2}.
\end{equation}
By \eqref{eq:axis-symbol} and \(Ak_1+Bt_1=0\), the polarization
obeys \(G/F=A/(dB)\). Passing from \(F=1\) to unit total displacement
rescales the first-order input by \(1/\sqrt{1+|G/F|^2}\). The required
cubic field coefficient is quadratic in that input, giving the last
formula of \eqref{eq:cost}. For the real perturbation
\(\delta\,\mathrm{Re}[(F,G)e^{im\vf}]\), its positive Fourier coefficient
carries a factor \(1/2\), so its positive \(2m\) forcing carries \(1/4\).

For the all-mode comparison return to the polynomial polarization
\(\mathbf{v}_1=d^2(B,-A)\) and the denominator \(t_{\rm den}\) in
\eqref{eq:pressure-T}.
Let \(\bar D=t_{\rm den}^2D\), and let \(E_{\rm dual}\) be \(t_{\rm den}^2\)
times the squared dual norm of \(\ell^TH_b\). All expressions here are
evaluated at \(t=T_-\) in the real quotient by \(P\). For
\((\ell_2,\ell_3)\) the dual Gram matrix is
\begin{equation}\label{eq:pressure-dual-gram}
 \frac{128}{9}\begin{pmatrix}324x^2-27x+1&27x-1\\27x-1&9x+1\end{pmatrix}.
\end{equation}
Equation~\eqref{eq:axis-symbol} gives the squared axis-displacement norm
of this polarization as \(x(xB^2+A^2)/(x-1)^2\). At an integer resonance the dual norm
is positive because \(q_b\ne0\). Clearing these positive norm factors
shows that \(C_{\rm unit}^2-116^2\) has the same sign as the polynomial
\begin{equation}\label{eq:pressure-comparison}
 U_*=\bar D^2(x-1)^4-116^2\,t_{\rm den}^2x^2(xB^2+A^2)^2 E_{\rm dual} .
\end{equation}
The resultant of \(P\) with \(U_*\bmod P\) has degree 102. Its square-free
factors have degrees \(62,1,1\) and multiplicities \(1,16,24\). After the shift \(x=9+y\), every monic factor
has strictly positive coefficients, including its constant term, so the
resultant is nonzero throughout \(x\ge9\).
The standalone script \nolinkurl{verify_cmp_certificates.py} derives the
nonzero rows of \(H_b\) in \eqref{eq:pressure-response}, checks the
elimination giving \(P\) and \(T_-\), and computes the degree-102 resultant. Isolating all real roots at \(x=9,49\)
and testing \(U_*\) on each isolating interval gives a positive sign
at both roots for \(x=9\) and all four for \(x=49\). Along a simple
real branch that sign persists by continuity and nonvanishing of the
resultant. The sole discriminant zero between \(36\) and \(49\) separates
these two ranges and is not an integer square. Finally, at \(m=2\), isolation in the quartic field gives
\begin{equation}\label{eq:pressure-min-intervals}
\begin{array}{c|cc}
c\text{ (rounded)} & C_F & C_{\rm unit}\\\hline
-2.057404747 &(115.547260,115.547261)&(110.971082,110.971083)\\
-0.646873073 &(432.744614,432.744615)&(24.669679,24.669680)
\end{array}
\end{equation}
Thus \(m=2\) attains both minima in
Theorem~\ref{th:press}, at different real roots of the quartic.
\end{proof}

\begin{proof}[Proof of Corollary~\ref{cor:pressure-total}]
Let \(P\) subtract the toroidal mean. The parameter regularity gives a
second-order Taylor expansion of \(P b_3\) in \(L^2(\chi,\vf)\) and
\(P b_3(0)=0\). If \(P\partial_\delta b_3(0)\ne0\), the quotient in
\eqref{eq:pressure-total} tends to \(+\infty\). Otherwise, continuity
makes \(\partial_\delta b_3(0)\) toroidally constant, and
Theorem~\ref{th:press} bounds the \(+2m\) coefficient of
\(\tfrac12\partial_\delta^2 b_3(0)\). The real strength has conjugate
coefficients at \(\pm2m\), so orthogonal projection onto this pair
gives an angular \(L^2\) norm of \(\sqrt2\) times the poloidal RMS
of the positive coefficient. This gives the bound in \eqref{eq:pressure-total},
with the equality of normalizations following from \eqref{eq:cost} on the
resonance line.
\end{proof}

\begin{samepage}
\noindent\textit{A cubic perturbation at first order.}
At \(m=2\), adding the first-order cubic harmonic
\(\lambda(u^3-3uv^2)e^{2i\vf}\), together with its conjugate, preserves
the retained linear compatibility equations. In the polarization of
\eqref{eq:pressure-doubling} it adds \(\lambda\Delta f\) to the doubled
forcing, with
\(\Delta f=(0,-28800c-167712/7,-1920c-16096/7)^T\).
Set \(D_\Delta=\det[K(2d),S(2d),\Delta f]\). At \(d=2i,\ t=T_-(c,4)\)
its remainder modulo \(P(c,4)\) has leading term \(98869248c^3\).
Since \(P(c,4)\) is irreducible over \(\Q\) (Section~\ref{sec:generic}), \(D_\Delta\ne0\) at both
resonances. Taking \(\lambda=-D/D_\Delta\) allows the two axis corrections
to solve the doubled jet equations with zero \(\delta^2r^3\) coefficient at \(+4\).
The total RMS still detects the first-order cubic variation.\par
\end{samepage}

\begin{proposition}[Large-\(\lvert m\rvert\) asymptotics]\label{prop:pressure-asymptotics}
On the decreasing-pressure branch of Theorem~\ref{th:press}, the unit-displacement
cost \(C_{\rm unit}\) grows as \(|m|^7\) on the two resonance branches with
\(c\sim\pm |m|/4\) and as \(|m|^8\) on the two with
\(c\sim(-1\pm\sqrt7)m^2/12\). The leading coefficients and the limiting
ratios \(C_F/C_{\rm unit}\) are given in \eqref{eq:pressure-asymptotic-cost}.
\end{proposition}

\begin{figure}[tbp]
\centering\includegraphics[width=\linewidth]{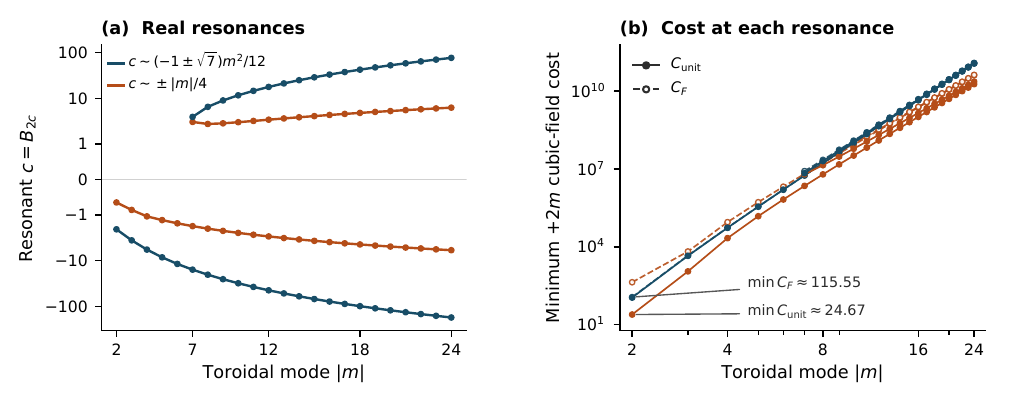}
\caption{Resonances on the decreasing-pressure branch for \(2\le m\le24\)
and the minimum poloidal RMS of the cubic coefficient of field strength in
mode \(+2m\). The \(c\)-axis is linear
for \(|c|\le1\) and logarithmic outside. Filled symbols denote unit total
displacement and open symbols unit radial displacement. Their global minima
occur at different \(m=2\) roots. Lines join integer samples.}\label{fig:pressure}
\end{figure}

\begin{proof}
Put \(\varepsilon_m=1/|m|\). For \(k=1,2\), let \(\deg_k P\) be the
largest weight \(ki+2j\) of a monomial \(c^ix^j\) in the quartic
\eqref{eq:poly}. The rescaled polynomial
\(P_k(y,\varepsilon_m)=\varepsilon_m^{\deg_k P}
P(y\varepsilon_m^{-k},\varepsilon_m^{-2})\) extends to
\(\varepsilon_m=0\). There \(P_1\) has the two simple roots \(y=\pm1/4\),
and \(P_2\) has the two nonzero simple roots \(y=(-1\pm\sqrt7)/12\).
The implicit function theorem gives a real branch near each of these
roots. At a simple root \(y_0\), the coefficients of
\(y(\varepsilon_m)=\sum_{n\ge0}y_n\varepsilon_m^n\) satisfy
\begin{equation}\label{eq:pressure-asymptotic-recursion}
 y_n=-\frac{[\varepsilon_m^n]P_k(\sum_{i<n}y_i\varepsilon_m^i,\varepsilon_m)}{\partial_yP_k(y_0,0)}
 \qquad(n\ge1).
\end{equation}
To fix the normalization, take the remainders in \(c\) modulo \(P\) of
\(\bar D^2(x-1)^4\) and
\(t_{\rm den}^2x^2(xB^2+A^2)^2 E_{\rm dual}\) from
\eqref{eq:pressure-comparison}. Their quotient is \(C_{\rm unit}^2\)
on the resonant branches. Put \(M=|m|\) and substitute
\(c=M^k y(1/M)\), \(x=M^2\) in the two remainders.
For \(k=1\), after factoring out \(M^{54}\) and \(M^{38}\), respectively,
the first nonzero coefficients in \(1/M\) occur at orders eight and six
by \eqref{eq:pressure-asymptotic-recursion}. The leading terms are
\(1000S_1M^{46}\) and \(49S_1M^{32}\) at either root \(y_0=\pm1/4\),
where \(S_1=2^{39}3^{22}\cdot5\cdot7^{10}\).
For \(k=2\), substitution of either nonzero root \(y_0\) into the
highest-weight terms already gives \(9S_2M^{56}\) and \(8S_2M^{40}\),
where \(S_2=2^{36}3^{16}7^{12}(15-96y_0)^2\).
Taking the positive square root of the quotient gives the leading cost.
For the last column below, \(C_F/C_{\rm unit}=1+|A/(dB)|^2\)
by \eqref{eq:cost} and the resonance polarization.
\begin{equation}\label{eq:pressure-asymptotic-cost}
\begin{array}{c|c|c}
 &C_{\rm unit}\text{ to leading order}&\lim C_F/C_{\rm unit}\\\hline
 c\sim\pm |m|/4 &(10\sqrt{10}/7)|m|^7&2\\
 c\sim(-1\pm\sqrt7)m^2/12 &(3\sqrt2/4)|m|^8&1 .
\end{array}
\end{equation}
These are the growth rates shown in Fig.~\ref{fig:pressure}.
\end{proof}

\section{First-order rigidity of the toroidal vacuum field}\label{sec:vac}

\begin{proof}[Proof of Theorem~\ref{th:vac}]
Let \(\phi\) denote the geometric cylindrical angle and \(\vf\) the
Boozer toroidal angle. Since \(\nabla\times\mathbf B=0\), the covariant
one-form \(\mathbf B^\flat=\beta\dd\psi+I\dd\theta+G_{\rm cov}\dd\vf\)
is closed.
Closure gives \(\partial_\theta\beta=I'\) and
\(\partial_\vf\beta=G_{\rm cov}'\). Periodicity then forces both flux
derivatives to vanish, and \(\beta\) depends only on \(\psi\).
Regularity gives \(I(0)=0\), hence \(I=0\). Set
\(\gamma_\delta(\psi)=G_{\rm cov}^{-1}\int_0^\psi\beta(s)\dd s\).
Then \(\mathbf B^\flat=G_{\rm cov}\dd(\vf+\gamma_\delta)\).
At the reference \(G_{\rm cov}=1\) and \(\mathbf B^\flat=\dd\phi\), so
choose the angular origins to give \(\vf+\gamma_0=\phi\).
Only the zero mode sees a variation of the toroidal period factor
\(G_{\rm cov}\). Thus the nonzero modes admit single-valued potentials.

For a nonzero mode of the vacuum perturbation write the magnetic
potential as \(\phi+\delta V(R,Z)e^{im\phi}\) to first order.
With \(d=im\) and \(x=m^2\), the solenoidal condition gives the
cylindrical Laplace equation in \eqref{eq:vacuum-mode}. The cylindrical field-line equation
\(\dd(R,Z)/\dd\phi=R(B_R,B_Z)/B_\phi\) has zero right-hand side for
the unperturbed toroidal field. Its first variation is
\(R^2(V_R,V_Z)e^{im\phi}\). To compare with periodic traces at fixed
transverse Boozer labels, note that the reference pitch is zero on a
smaller disk. It is integer there by exact toroidal return and
one-turn chart injectivity, and the nonzero reference slope
\(b_1=au\) fixes its axis value to zero. The reference meridional
coordinates are therefore independent of toroidal angle. Varying the
shift \(\gamma_\delta\) thus contributes no advection of the reference
strength. The fixed shift multiplies its first variation in mode \(m\)
by \(e^{-im\gamma_0}=1+O(r^2)\), leaving \(g_2,g_3\) unchanged since
\(g_0=g_1=0\). In the
linearized fixed-label equation the pitch variation multiplies the
poloidal derivative of those reference coordinates, so that product has
only toroidal mode zero. At \(m\ne0\) the periodic derivative divides
the resulting meridional response by \(d\). At the unit circle this
identifies \((F,G)=(V_R,V_Z)/d\). At fixed magnetic labels the first-order strength
coefficient \(g\) combines the toroidal field perturbation \(dV/R\)
and advection of \(1/R\) by the radial displacement \(R^2V_R/d\), giving
\begin{equation}\label{eq:vacuum-mode}
 g=-\frac{RV_R+xV}{dR},\qquad
 V_{RR}+V_R/R+V_{ZZ}-xV/R^2=0 .
\end{equation}
Plunk and Helander derive the linearized vacuum and quasi-axisymmetry
equations in meridional coordinates and show that on an open volume
they admit no nontrivial perturbation with \(|m|\ge2\)
\cite[Sec.~3 and Appendix~F]{PlunkHelander2018}. To compare their
equations with the local coefficients here, put \(\Pi=-RV\) and
\(\Delta^*=\partial_R^2-R^{-1}\partial_R+\partial_Z^2\). Then
\eqref{eq:vacuum-mode} gives \(R^2\Delta^*\Pi=(x-1)\Pi\), and
\((x-1)\Pi+R\partial_R\Pi=dR^2g\). Thus \(g\) measures the
departure from their quasi-axisymmetry equation. Eliminating derivatives
of \(V\) with \eqref{eq:vacuum-mode} gives the finite-jet identity
\begin{equation}\label{eq:vacuum-jet-identity}
 2x(x-1)V=-d\,[R^3(g_{RR}+g_{ZZ})+R^2g_R+(x-1)Rg].
\end{equation}
Set \(\xi=R-1,\ z=Z\) and denote ordinary monomial coefficients by \(g_{ij}\).
At \((1,0)\), evaluate \eqref{eq:vacuum-jet-identity} and its derivatives
in \(Z\) and \(R\). Since \(g_0=g_1=0\), this gives three constraints on
the quadratic and cubic coefficients,
\begin{equation}\label{eq:vacrows}
\begin{gathered}
 \mathbf g=(g_{20},g_{11},g_{02},g_{30},g_{21},g_{12},g_{03})^T,\\
 L_v\mathbf g=(x-1)(F,-xG,-xF)^T,\qquad
 L_v=\begin{pmatrix}1&0&1&0&0&0&0\\
 0&1/2&0&0&1&0&3\\4&0&3&3&0&1&0\end{pmatrix}.
\end{gathered}
\end{equation}
Let \(W_n\) be the Gram matrix of the monomials of degree \(n\) for the
poloidal norm, and \(W_v=\operatorname{diag}(W_2,W_3)\).
Angular integration yields
\begin{equation}\label{eq:vacuum-dual-gram}
 L_vW_v^{-1}L_v^T=\begin{pmatrix}4&0&14\\0&34&0\\14&0&83\end{pmatrix}.
\end{equation}
For \(b_v=(x-1)(F,-xG,-xF)^T\), the minimum of
\(\mathbf g^*W_v\mathbf g\) on \(L_v\mathbf g=b_v\) is
\(b_v^*(L_vW_v^{-1}L_v^T)^{-1}b_v\). Substitution gives the
right side of \eqref{eq:joint}. Retaining the first row alone gives the
quadratic bound in \eqref{eq:single}. When \(g_2=0\), the second row acts on the cubic
sector with squared dual norm 32 and gives the cubic bound.

To see that the joint minimizer is available for a harmonic potential, put
\(U=V/d\). On \(z=0\) prescribe the Cauchy jets at \(\xi=0\)
\begin{equation}\label{eq:vacuum-cauchy}
\begin{aligned}
 U&=-F/x+F\xi-(x+1)F\xi^2/2+f_3\xi^3+f_4\xi^4+O(\xi^5),\\
 U_Z&=G-xG\xi+h_2\xi^2+h_3\xi^3+O(\xi^4).
\end{aligned}
\end{equation}
There is an explicit harmonic realization of these finite data. Set
\(M=|m|\), \(s=R^2\) and \(U=R^M P(s,Z)\). For \(P=\sum_j p_j(s)Z^j\),
\eqref{eq:vacuum-mode} gives
\[
 p_{j+2}=-\frac{4\{s p_j''+(M+1)p_j'\}}{(j+1)(j+2)}.
\]
Take \(p_0,p_1\) to be the Taylor polynomials at \(s=1\) of
\(R^{-M}U(R,0)\) and \(R^{-M}U_Z(R,0)\) from the prescribed data,
through orders four and three, respectively. The recurrence lowers
degree in \(s\), so the sum terminates and exactly solves the
harmonic equation. This matches the needed finite derivatives at the axis.
Writing \(L_x=\partial_R^2+R^{-1}\partial_R-x/R^2\), successive pairs of
\(Z\)-derivatives act as \(-L_x\) on these data. Substitution in \(g\) gives
an affine map of \((f_3,f_4,h_2,h_3)\) to \(\mathbf g\).
The minor for \((g_{20},g_{30},g_{11},g_{21})\) is triangular with
diagonal \((-3,-4,-2,-3)\) and determinant 72, so the
image is a four-dimensional affine subspace. The three rows in \eqref{eq:vacrows} are independent, so
their solution space in seven coefficients also has dimension four.
The two affine spaces coincide. The Riesz minimizer is attained. For the first single-order
bound take the Cauchy jets of \(G=0\), \(U_Z=0\) and
\(U(R,0)=-FR^{-x}/x-(x-1)F\xi^3/6\), giving
\(g_2=(x-1)F(\xi^2+z^2)/2\). For the second take \(F=0\), \(U=0\) on the
plane and \(U_Z=GR^{-x}+x(x-1)G\xi^3/12\). This gives \(g_2=0\) and
\(g_3=-x(x-1)Gz(\xi^2+z^2)/4\).
Adding the conjugate mode gives real local harmonic potentials attaining
the bounds on the field-strength coefficients. For a unit
displacement, the minimum joint RMS over \(|m|\ge2\) is \(12/\sqrt{34}\).
It is attained at \(|m|=2\) in the vertical polarization.
Exact quasi-axisymmetry annihilates all the nonzero toroidal coefficients of
\(g\), so both components of the axis displacement vanish.
\end{proof}
\begin{figure}[tbp]
\centering\includegraphics[width=\linewidth]{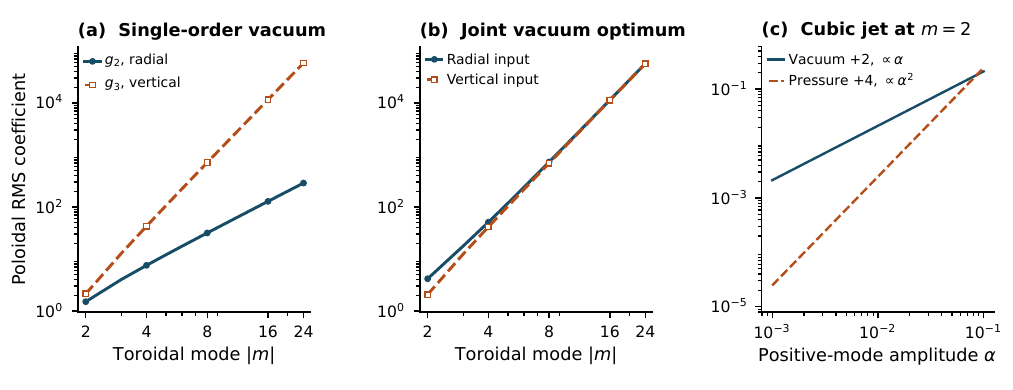}
\caption{Vacuum coefficient bounds for a pure radial or vertical axis
displacement. Panels (a) and (b) show the single-order and joint optima,
respectively. Panel (c) compares the relevant cubic Taylor terms for
\(m=2\) as the norm \(\alpha\) of the positive Fourier coefficient of the
axis displacement varies. In vacuum a vertical displacement with \(g_2=0\)
costs \(12\alpha/\sqrt{32}\) in mode \(+2\). On the pressure branch the
minimum over polarizations is approximately \(24.66968\alpha^2\) in
mode \(+4\).}\label{fig:vac}
\end{figure}

\section{Uniform obstruction in a ten-parameter family}\label{sec:generic}

\begin{proof}[Proof of Theorem~\ref{th:generic}]
Let \(\Q(X)\) denote the rational function field of the ten parameters in
Theorem~\ref{th:generic}. Before perturbing the circular axis, we must
determine its remaining constants. At the unit circle \eqref{eq:ric}
first gives \(w=2a^2I_2/(1+a^4)\). The coefficients that determine
\(B_{20}\) and then \((b_{30},\iota_2)\) are
\begin{equation}\label{eq:circular-linear-coefficients}
\begin{aligned}
 \alpha&=\partial_{B_{20}}E_2=\frac{2w(a^4-3)}{a^3},\\
 \Gamma&=\frac{\partial(E_d,E_a)}{\partial(b_{30},\iota_2)}
 =\begin{pmatrix}6w(a^4-2)/a^3&(a^4+3)/a^2\\
                    6w/a^3&(3a^4+1)/a^2\end{pmatrix}.
\end{aligned}
\end{equation}
Here \(\det\Gamma=6w(3a^8-6a^4-5)/a^5\). To see why the two linear
systems suffice, assign weight one to \(p_2\) and the quadratic strength
coefficients, and weight two to the cubic strength coefficients and
\(\iota_2,I_4,p_4\). The remaining quantities have weight zero.
In \eqref{eq:closure} all denominator factors are powers of
\(\bar\eta,\kap,L,w\). Applying these weights to the recursion bounds the
weighted degrees of \((E_2,E_d,E_a)\) by \((1,2,2)\).
Thus \(E_2\) is affine in \(B_{20}\). Once this row determines \(B_{20}\),
the two cubic rows are affine in \((b_{30},\iota_2)\) with coefficient
matrix \(\Gamma\). The three constants are uniquely determined on the chart
\begin{equation}\label{eq:chart}
 a(1+a^4)I_2(a^4-3)(3a^8-6a^4-5)\ne0.
\end{equation}

We next ask at which toroidal frequencies a displacement of this axis
can satisfy the three linearized equations. As in Section~\ref{sec:pressure},
\(K(d)\) and \(S(d)\) are the columns obtained by varying curvature and
torsion, with \(d=im\) for mode \(m\). Their row order is \(E_2,E_d,E_a\).
Write \(A=K_2\) and \(B=S_2\) for their first entries. The vector
\((B,-A)\) solves the first row. Its residuals in the two cubic rows
are the signed minors
\begin{equation}\label{eq:linear-cubic-minors}
 G_a=B K_d-A S_d,\qquad G_b=B K_a-A S_a .
\end{equation}
At every linear resonance both minors vanish, including the case \(A=B=0\).
To determine their dependence on frequency, linearize \eqref{eq:ric} for
curvature and torsion amplitudes \(k_1,t_1\). The result
\(d\sigma_1=-2w(1-a^4)k_1-2a^2t_1\) shows that multiplying each column
by \(d\) clears the frequency denominator. Substituting these columns
in \eqref{eq:shape-recursion} and \eqref{eq:closure} gives the following
powers in the original minors before solving the constant equations.
The final column gives the coefficient of \(d^6\).
\begin{equation}\label{eq:minor-fourier-powers}
\begin{array}{c|c|c}
 &\text{powers of }d &[d^6]\\\hline
 G_a&-1,0,1,2,3,4,5,6&16w(a^4-1)^2(1+a^4)/a^7\\
 G_b&-1,0,1,2,3,4,6&8w(a^4-1)^2/a^7 .
\end{array}
\end{equation}
The leading coefficients depend only on \(a,w\) and hence retain these
expressions after solving for \(B_{20},b_{30},\iota_2\). Setting
\(s=j=l=0\) with independent \(I_4,p_4\) leaves only degrees \(0,2,4,6\).
In the full family a simple pole at the origin occurs even after the
constant equations have been imposed. For \(a=2,w=1/3,p_2=-1/7\),
\(c=t=0,s=1/2,j=1,l=-1,I_4=1,p_4=-2\), the residues of
\(G_a,G_b\) are \(7103863191757/894795174\) and
\(540195525293/1789590348\).

At a linear resonance we must also enforce the three equations at frequency
\(2m\). Choose \(\mathbf{v}_1=d^2(B,-A)\) and let \(f(d;\mathbf{v}_1)\) be their quadratic forcing,
the coefficient of \(e^2\) with both second-order axis corrections set to
zero, as in Section~\ref{sec:pressure}. Solvability requires
\begin{equation}\label{eq:quadratic-determinant}
 Q(d)=\det[K(2d),S(2d),f(d;\mathbf{v}_1)]=0 .
\end{equation}
The determinant is a Laurent polynomial over \(\Q(X)\). Near \(d=0\)
the chosen \(\mathbf{v}_1\) is \(O(d)\). The Riccati equation then gives
\(\sigma_1=O(1)\), \(\sigma_2=O(d^{-1})\). In the amplitude expansion
each quadratic Taylor coefficient depends linearly on the second-order
variations and quadratically on the first. Thus \(f\) has at most a
simple pole, as do \(K(2d)\) and \(S(2d)\), which gives \(d^3Q\in\Q(X)[d]\).

To exclude a common solution at every physical frequency with one
condition on the parameters, use the fact that the background parameters are real.
At \(d=im\) complex conjugation sends \(d\) to \(-d\). A linear resonance
therefore makes each minor vanish at both arguments. For a Laurent
polynomial \(\Lambda\) write \(\ev(\Lambda)=(\Lambda(d)+\Lambda(-d))/2\), and define
\begin{equation}\label{eq:even-minors}
 E=\ev(G_a),\qquad F_e=\ev(G_b),\qquad H_e=E-2(1+a^4)F_e .
\end{equation}
The even parts remove the simple poles. The leading coefficients in
\eqref{eq:minor-fourier-powers} cancel in \(H_e\), so its degree is at
most four. Thus \((E,F_e)\) and \((H_e,F_e)\) are polynomial pairs that
vanish at each physical resonance. The original pair \((dG_a,G_b)\)
also vanishes there because \(d\ne0\).

In each frequency chart, denote the first member of the pair by \(\Phi_1\)
and the second by \(\Phi_2\). In the third chart the Laurent coefficient of \(d^{-1}\) in \(\Phi_2=G_b\) is retained.
The three choices and the respective required degrees \(k\) of \(\Phi_1\) are
\begin{equation}\label{eq:charts}
 (k,\Phi_1,\Phi_2)=(6,E,F_e),\qquad(4,H_e,F_e),\qquad(7,dG_a,G_b).
\end{equation}
Impose \(\deg_d \Phi_1=k\) and \(\Phi_1(0)\ne0\). Dividing by the leading
coefficient \(\lc(\Phi_1)\) gives the monic polynomial \(\Phi_1/\lc(\Phi_1)\). Its quotient algebra over
\(\Q(X)\) has basis \(1,d,\ldots,d^{k-1}\), and \(\Phi_1(0)\ne0\) makes \(d\)
invertible there even for repeated roots. We can therefore take the
class of the Laurent polynomial \(\Phi_2+Q\) in this algebra. Impose the
additional condition that multiplication by this class be invertible,
\begin{equation}\label{eq:multiplication-norm}
 \mathcal{N}_{\Phi_1}(\Phi_2+Q)
 =\det\!\left[\text{multiplication by }\Phi_2+Q
     \text{ in }\Q(X)[d]/(\Phi_1/\lc(\Phi_1))\right]\ne0 .
\end{equation}
A nonzero norm makes \(\Phi_2+Q\) nonzero at each root of \(\Phi_1\). At a
physical resonance \(\Phi_2=0\) as well, so this test forces \(Q(d)\ne0\)
at that frequency. Clearing the scalar denominators on \eqref{eq:chart}
defines a Zariski-open set for each choice in \eqref{eq:charts}. Their
union \(U\) is specified entirely by the circular parameters, before
any integer mode is chosen.

To verify nonemptiness on the resonance locus, fix \(a=4/5,\ w=2/7,\)
\(p_2=-1/9\), so \(I_2=881/2800\). Set the five additional parameters to
zero. At \(m=2\) the two minors are affine in \(t\). Eliminating \(t\)
gives an irreducible quartic in \(c\) over \(\Q\) with invertible
elimination pivot. Its two real roots lie respectively
in \((-138/67,-35/17)\) and \((-73/41,-89/50)\).
The field and both real embeddings can therefore be treated at once.
Reduction at either good prime in Table~\ref{tab:open} sends the quartic
to zero at the indicated \(c\); the denominator and degree checks in the
quotient survive. The norm in the quotient of dimension six has nonzero
residue, so it is nonzero in characteristic zero at both real embeddings.
The same argument applies in dimension four at both \(m=2\) roots of
\eqref{eq:poly} on the pressure slice. To check irreducibility, reduce
the primitive quartics for dimensions six and four modulo \(37\) and \(29\),
respectively. In each characteristic \(p\) the reduction
has degree four and is coprime to \(c^{p^2}-c\), excluding
linear and quadratic factors.
In dimension seven the norm is
nonzero at the rational point in Table~\ref{tab:open} with all five
additional parameters nonzero. The reductions of \(dG_a,dG_b\) at this
point preserve their degrees and are coprime. The two polynomials are
therefore coprime over \(\Q\), and the linearized symbol has full rank
for every \(|m|\ge2\). These witnesses make \(U\), and its restriction to
\(\A^7\), dense by irreducibility.

Now fix real parameters in \(U\) and suppose that the linearized symbol
drops rank at \(d=im\). The argument following
\eqref{eq:multiplication-norm} gives \(Q(d)\ne0\). In particular,
\(\mathbf{v}_1\ne0\): at \(\mathbf{v}_1=0\) the quadratic forcing vanishes and hence \(Q=0\).
Hence \((A,B)\neq 0\), the first-order kernel is precisely the line spanned
by \(\mathbf{v}_1\), and \(Q(d)\neq 0\) rules out any continuation at \(2m\). With the parameters
fixed, \(\Phi_1\) has only finitely many roots, so a tangent supported on several
non-rigid modes has a largest positive frequency. Applying the argument
of Section~\ref{sec:pressure} at twice that frequency completes the proof.
\end{proof}

\section{Discussion}\label{sec:discussion}

On the pressure branch of Theorem~\ref{th:press}, the two conditions
\(P(c,m^2)=0\) and \(b_{32}=T_-(c,m^2)\) select the quadratic and cubic
coefficients of field strength at a resonance. Moving the axis in the kernel
then leaves the first variation of the constraints equal to zero. For a real displacement
\(\delta\,\mathrm{Re}[(F,G)e^{im\vf}]\) with \(|F|^2+|G|^2=1\), under the
cubic tangent prescription of Theorem~\ref{th:press} the sharp bound is
\(C_{\rm unit}/4\) on the poloidal RMS of the \(\delta^2r^3\) coefficient in
mode \(+2m\) by \eqref{eq:cost}. Varying radius and axis amplitude separately
isolates this coefficient. The residual in the stopping criterion is the excess of the measured RMS over
the sharp bound. Once the excess falls below the discretization and fitting
uncertainty, the residual is indistinguishable from numerical noise.

In optimizations with DESC \cite{DudtEtAl2023DESC} or SIMSOPT
\cite{LandremanEtAl2021SIMSOPT}, \(N_{\rm fp}\) identical field periods
restrict toroidal axis harmonics to integer multiples of \(N_{\rm fp}\),
with \(m=N_{\rm fp}\) the lowest permitted positive mode. On the pressure branch \(p_2=-1/7,\ I_2=1/3\), the
minimum \(C_{\rm unit}\simeq24.66968\) occurs at \(m=2\) and
\(B_{2c}\simeq-0.646873\). For \(|m|\ge3\), Theorem~\ref{th:press} gives
\(C_{\rm unit}>116\), a lower bound nearly five times the two-period minimum.
Together with the \(|m|^7\) and \(|m|^8\) growth laws of
Proposition~\ref{prop:pressure-asymptotics}, this favors the two-period
fundamental near the circle and gives a local rationale for the choice of
\(N_{\rm fp}=2\) in the quasi-axisymmetric design of Landreman and Paul
\cite[Figs.~2--4]{LandremanPaul2022}.
The two \(m=2\) roots have different ratios of vertical to radial
displacement. At fixed total displacement, the factor \(1+|G/F|^2\)
in \eqref{eq:cost} favors the root that puts more of its displacement
into torsion and less into radial bending, reversing the ordering of the
costs at fixed radial amplitude.

The toroidal vacuum background has \(w=0\) and a first-order obstruction in
\(\delta\) (Theorem~\ref{th:vac}). On the pressure branch the current gives
\(w=1/3\), and at each discrete resonance a displacement in the kernel
satisfies the linearized cubic quasi-axisymmetry equations. Its quadratic self-interaction
forces a field-strength variation at order \(\delta^2r^3\) in mode \(2m\)
(Theorem~\ref{th:press}). Figure~\ref{fig:vac}(c) compares the cubic
coefficients for \(m=2\) at positive Fourier displacement amplitude
\(\alpha\). For a vertical displacement with \(g_2=0\), the sharp vacuum bound is
\(12\alpha/\sqrt{32}\) in mode \(+2\) by \eqref{eq:single}, while the sharp finite-pressure bound is
approximately \(24.66968\alpha^2\) in mode \(+4\). The quadratic bound
lies below the linear one for small \(\alpha\) and exceeds it when
\(\alpha>(12/\sqrt{32})/\min C_{\rm unit}\) in this comparison.

The open set \(U\) of Theorem~\ref{th:generic} allows variations in the
higher-order profiles \(p_4,I_4\) and in the coefficients \(s,j,l\) that
break up-down symmetry. At each point of \(U\), every first-order resonance
at \(|m|\ge2\) is obstructed at \(2m\).
The real resonant examples in Table~\ref{tab:open} lie on the symmetric
slice \(s=j=l=0\). The rational example with broken up-down symmetry
exhibits the other possibility in \(U\), full rank already at first order.

\subsection*{Scope and open questions}
The theorems concern a regular Boozer chart near a circular axis, the first
two variations of that axis, and the Taylor coefficients through degree three
in radius. A family whose axis is stationary to first order requires a higher-order variation. A reference axis of different curvature or torsion changes the
linearized equations, and a bound on a full flux surface requires control of
higher radial terms. In a perturbation about axisymmetry, Sengupta et al.\
related the geometry of compact configurations to the localization of ridges
on a prescribed flux surface \cite[Sec.~3]{SenguptaEtAl2026}. Their surface observable gives a concrete
finite-radius comparison for a continuation from the axis.

Different physical assumptions also change the compatibility equations.
Rodr\'iguez and Bhattacharjee allowed anisotropic pressure in the near-axis
equations \cite{RodriguezBhattacharjee2021} and obtained second-order
solutions about a circular axis \cite{RodriguezBhattacharjee2021II}.
Fu et al.\ used these equations to construct a quasi-axisymmetric
near-axis expansion through sixth order and examined its convergence
numerically \cite[Sec.~7]{FuEtAl2025}.
Constantin, Drivas and Ginsberg constructed nonsymmetric equilibria on
nested tori sustained by a small body force \cite{ConstantinDrivasGinsberg2021}.
Burby, Cho and Ruth obtained an existence result at prescribed magnetic
topology for an elasticized plasma energy \cite{BurbyChoRuth2026}.
Each modification alters force balance; comparing it with the scalar-pressure case amounts to projecting the extra force at mode \(2m\) onto the obstructed compatibility direction.

\subsection*{Disk residuals on three fixed axes}
\begin{figure}[tbp]
\centering\includegraphics[width=\linewidth]{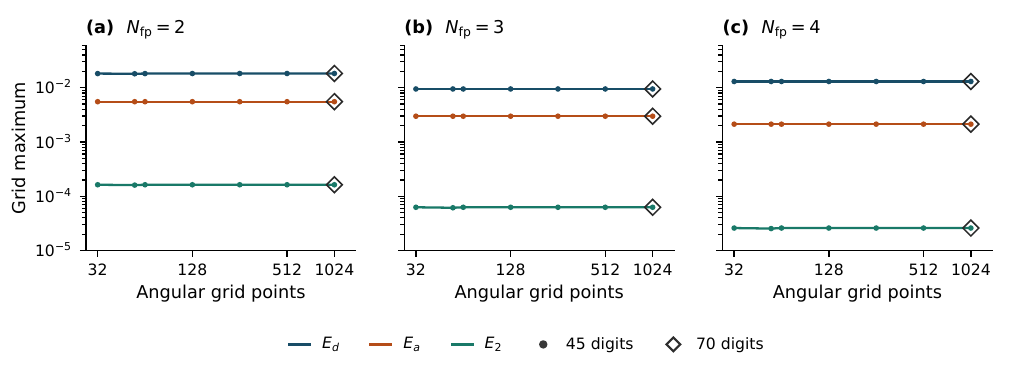}
\caption{Grid maxima of the quadratic and two cubic disk residuals on frozen
axes with two, three and four field periods. The grid is uniform in geometric
angle. The 45-digit calculation uses 32, 55, 64, 128, 256, 512 and 1024 nodes;
the 70-digit calculation repeats the 1024-node evaluations. Overlapping
symbols represent separate arithmetic evaluations of the same input.}
\label{fig:frozen}
\end{figure}

Each non-axisymmetric axis in Fig.~\ref{fig:frozen} has two radial cosine
and two vertical sine harmonics. Appendix~\ref{app:frozen} specifies the
axis, section and profile coefficients. Holding them fixed, we evaluate
\eqref{eq:ric}--\eqref{eq:closure} on successively finer grids, using
arclength to convert derivatives with respect to the geometric toroidal angle
to derivatives with respect to the Boozer angle.
For each of four residuals we take the RMS and the maximum absolute value
over the grid. At 1024 nodes the largest change in these eight quantities
between 45 and 70 decimal digits is below \(3\times10^{-26}\) in all three cases. On the
two-period axis the larger relative change of the two cubic maxima from 512
to 1024 nodes is \(2.27\times10^{-5}\) or less. Figure~\ref{fig:frozen}
reports the mesh dependence directly. The frozen-axis configurations also have a nonzero
quadratic residual, so the cubic quantities are conditional residuals on those
same axes. These three axes with \(p_2>0\) provide a multiprecision convergence
benchmark for the disk recurrence, whose equations apply to either sign of
\(p_2\).

\appendix
\section{Resultants and reductions over finite fields}\label{app:audit}

\subsection*{The pressure resultant}
The resultant in \eqref{eq:43} tests whether the linear resonance and
the quadratic continuation condition can hold at the same value of \(c\).
Write \(T_-=t_{\rm num}/t_{\rm den}\) as in Section~\ref{sec:pressure},
and let \(\operatorname{rem}_{c,P}\) denote the Euclidean remainder on
division by \(P(c,x)\) in the variable \(c\). For the polarization
\(\mathbf{v}_1=d^2(B,-A)\), substitute \(d^2=-x\) in the doubled-mode determinant \(D\)
and form
\begin{equation}\label{eq:pressure-remainder}
 R(c,x)=\operatorname{rem}_{c,P}\!
 \left(t_{\rm den}^{\,2}D(c,x,t_{\rm num}/t_{\rm den})\right).
\end{equation}
The factor \(t_{\rm den}^2\) clears the denominator from \(T_-\), and the
leading coefficient of \(P\) in \(c\) is constant. Thus \(R\) is a
polynomial in \(c,x\) and agrees with the cleared determinant at every
root of \(P\).
The Sylvester determinant \(\Res_c(P,R)\) has degree 43 in \(x\).
Divide out \(x^8(7x+4)^{12}\) and take the primitive integral polynomial
with negative leading coefficient. In descending order the coefficients of
the resulting \(H_{23}\) modulo 17 are
\begin{equation}\label{eq:h23-coefficients}
 (15,2,5,9,2,2,5,3,9,12,13,15,2,4,15,6,4,14,3,12,8,3,0,2).
\end{equation}
Evaluating the polynomial from \eqref{eq:h23-coefficients} at each
element of \(\F_{17}\) in the order \(0,\ldots,16\) gives
\begin{equation}\label{eq:h23-values}
 (2,12,7,9,14,2,11,8,11,6,4,1,14,6,11,12,3).
\end{equation}
Every residue in \eqref{eq:h23-values} is nonzero. An integer root of
\(H_{23}\) would reduce to a root modulo 17, so \(H_{23}\) is nonzero at
every integer \(x=m^2\).

\subsection*{An obstruction in the uneliminated equations}
To check the obstruction directly in \eqref{eq:raw}, specialize to mode
\(m=2\) at the two primes in Table~\ref{tab:rank}. In each field
\(\F_p\), the table supplies \(c,t\) and a square root \(i\) of \(-1\).
Use \(d=2i\) and the truncated amplitude variable \(e\) with
\(e^3=0\) and \(\partial_\vf e=de\).
Take the decreasing-pressure background in \eqref{eq:base}. In \eqref{eq:raw}, \(B_0=1\),
\(H=1-p_2q\) to the required order, \(I/q=1/3\), and
\(\beta=-4p_2v/w+p_2(3-4c)uv/w\).
Multiplication by \(b^2\) preserves the equations because its constant term
is one. For fixed
\(\nu=1,2\), form a 33-component vector \(\mathcal R_{\nu}\) from the
coefficients of \(e^{\nu}\), in three consecutive blocks \(n=1,2,3\).
The four residual polynomials in block \(n\) are
\begin{equation}\label{eq:uneliminated-row-order}
   (b^2J)_{n-1},\quad (b^2S)_n,\quad (b^2A)_n,\quad (b^2C)_n .
\end{equation}
Within each homogeneous polynomial the exponent of \(v\) increases from
zero. The block lengths are \(7,11,15\).

Set \(\kap=1+k_1e+k_2e^2,\ \tau=t_1e+t_2e^2\).
The transverse shape of degree one has \(X_1=u/\kap\),
\(Y_1=\kap v+y_{10}u\) and \(Z_1=0\), with \(y_{10}=0\) at \(e=0\).
At \(e=0\), solve the three blocks successively for
\(Z_2\), then \((X_2,Y_2,Z_3)\), and finally \((X_3,Y_3,Z_4)\).
Let \([e^{\nu}]\) denote extraction of the amplitude coefficient at degree \(\nu\).
Collect the unknowns into a vector \(z\) in the order
\begin{equation}\label{eq:uneliminated-column-order}
 [e^{\nu}]y_{10};\quad [e^{\nu}](Z_2,X_2,Y_2,Z_3,X_3,Y_3,Z_4);
 \quad k_{\nu},t_{\nu} ,
\end{equation}
again with increasing \(v\)-power in each polynomial. These 29 unknowns
enter \(\mathcal R_{\nu}(z)\) affinely once the lower amplitude coefficients
are fixed. With \(\mathbf e_j\) the \(j\)th coordinate vector, the
equation \(\mathcal R_{\nu}(z)=0\) therefore has the matrix form
\begin{equation}\label{eq:uneliminated-affine-system}
 \mathcal Lz=\mathbf r,\qquad
 \mathcal L_{\cdot j}=\mathcal R_{\nu}(\mathbf e_j)-\mathcal R_{\nu}(0),\qquad
 \mathbf r=-\mathcal R_{\nu}(0).
\end{equation}
At \(\nu=1\) the normalization \(F=1\) gives \(k_1=3\). The first-order
pairs \((k_1,t_1)\) are \((3,41)\) and \((3,87)\), in order of
increasing prime. They fix the forcing at \(\nu=2\).

\begin{table}[htbp]
\caption{Ranks of \(\mathcal L\) and \([\mathcal L\mid\mathbf r]\) in the
uneliminated pressure system. The last column is the doubled-mode
obstruction.}\label{tab:rank}
\centering
\begin{tabular}{rrrrccr}\toprule
\(p\)&\(c\)&\(t\)&\(i\)&mode \(2\)& mode \(4\)&
\(\lambda^T\mathbf r\bmod p\)\\\midrule
73 &14&2 &27&(28,28)&(29,30)&4\\
113&59&87&15&(28,28)&(29,30)&107\\\bottomrule
\end{tabular}
\end{table}

The augmented rank increases at \(\nu=2\) in both fields. An explicit
test is to multiply \eqref{eq:uneliminated-affine-system} by a left
null vector \(\lambda^T\). In the block order
\eqref{eq:uneliminated-row-order}, the two vectors are
\begin{equation}\label{eq:pressure-left-null-vectors}
\begin{aligned}
\lambda_{73}^{T}=\big(&0,0,0,37,40,59,21;\\
  &68,64,50,16,52,16,56,40,60,61,26;\\
  &20,52,48,69,30,23,17,0,34,66,70,44,7,1,0\big),\\
\lambda_{113}^{T}=\big(&0,0,0,44,95,107,46;\\
  &49,35,89,91,36,45,94,44,92,57,54;\\
  &49,14,37,14,60,80,67,0,3,88,110,104,25,1,0\big).
\end{aligned}
\end{equation}
In both cases \(\lambda^T\mathcal L=0\). Table~\ref{tab:rank} gives
\(\lambda^T\mathbf r\ne0\), so the equations at the doubled frequency
are inconsistent.

\subsection*{Norms in the quotient algebras}
The quotient norm in \eqref{eq:multiplication-norm} can be evaluated
by a finite matrix at each of the three parameter choices.
For a triple \((k,\Phi_1,\Phi_2)\) in \eqref{eq:charts}, let
\(\widehat{\Phi}_1=\Phi_1/\lc(\Phi_1)\) and \(\tilde{q}=(\Phi_2+Q)\bmod\widehat{\Phi}_1\). If a Laurent
term occurs, represent \(d^{-1}\) by the inverse of \(d\) modulo \(\widehat{\Phi}_1\);
this exists since \(\Phi_1(0)\ne0\). In the power basis, column \(j+1\)
of the multiplication matrix is the coefficient vector of
\(d^j\tilde{q}\bmod\widehat{\Phi}_1\), \(0\le j<k\). Since \(\widehat{\Phi}_1\) is monic,
the determinant of this matrix is the resultant
\(\Res_d(\widehat{\Phi}_1,\tilde{q})\).

For \(k=6\) take \(a=4/5,\ w=2/7,\ p_2=-1/9\); for \(k=4\) take the
decreasing-pressure background of Theorem~\ref{th:press}. Both have
\(I_4=p_4=s=j=l=0\). At the four reductions of these two algebraic
witnesses, \(\gcd(\Phi_1,F_e)=d^2+4\); the column headed \(Q_*\) gives
the residue of \(Q\) modulo this common factor. For \(k=7\), retain
the \(k=6\) values of \(a,w,p_2\) and use
\((c,t,I_4,p_4,s,j,l)=(3,5,1,2,1,3,2)\). Here
\(\gcd(dG_a,dG_b)=1\) at each prime, and \(\Phi_2=G_b\) includes its odd part.

\begin{table}[htbp]
\caption{Good reductions of the three frequency charts. \(\Phi_1(0)\) is given
before monic normalization. The rational witness for \(k=7\) is
nonresonant.}\label{tab:open}
\centering
\begin{tabular}{crrrrr}\toprule
\(k\)&\(p\)&\((c,t)\)&\(\Phi_1(0)\)&\(Q_*\)&\(\mathcal N_{\Phi_1}\)\\\midrule
6&73 &(8,26)&50&53&61\\
6&113&(42,60)&8&96&8\\
4&73 &(14,2)&25&68&19\\
4&113&(59,87)&111&97&26\\
7&73 &(3,5)&32&--&67\\
7&113&(3,5)&74&--&69\\\bottomrule
\end{tabular}
\end{table}

For an independent evaluation of each entry \(\mathcal N_{\Phi_1}\) in
Table~\ref{tab:open}, the following lists give the coefficients of
\(\widehat{\Phi}_1-d^k\) and \(\tilde{q}\), beginning with the constant term. Together
with the multiplication rule above they determine the full matrix.
\begin{equation}\label{eq:quotient-polynomial-coefficients}
\begin{array}{rr|l|l}
k&p&\widehat{\Phi}_1-d^k&\tilde{q}\\ \hline
6&73 &(30,0,36,0,2,0)&(27,0,43,0,58,0)\\
6&113&(25,0,100,0,91,0)&(109,0,2,0,35,0)\\
4&73 &(9,0,61,0)&(30,0,27,0)\\
4&113&(95,0,56,0)&(57,0,103,0)\\
7&73 &(63,45,39,18,64,15,64)&(64,12,65,22,47,6,21)\\
7&113&(90,75,23,58,103,79,18)&(32,91,2,33,36,20,69)
\end{array}
\end{equation}
All denominators are invertible at the indicated primes, and the
specialized polynomials retain their degrees. A
nonzero residue of the norm therefore proves its nonvanishing at the
corresponding characteristic-zero point.

\section{Parameters of the three fixed magnetic axes}\label{app:frozen}
For \(N_{\rm fp}\) field periods set \(\xi=N_{\rm fp}\phi_{\rm geo}\),
where \(\phi_{\rm geo}\) is the cylindrical angle.
The unscaled axis \(\mathbf x_{\rm raw}\) and tilt \(\sigma\) are
\begin{equation}\label{eq:frozen-axis}
\begin{aligned}
 R&=1+A\cos\xi+A_2\cos(2\xi),& Z&=Z_1\sin\xi+Z_2\sin(2\xi),\\
 \sigma&=\sum_{k=1}^{12}h_k\sin(k\xi).
\end{aligned}
\end{equation}
At \(\xi_j=2\pi j/n\), \(0\le j<n\), put
\(\lambda_j=|\partial_{\phi_{\rm geo}}\mathbf{x}_{\rm raw}|_j\) and
\(\bar\lambda=n^{-1}\sum_j \lambda_j\). Use the curvature and torsion of
\(\mathbf x_{\rm raw}/\bar\lambda\) and the Boozer derivative
\(N_{\rm fp}(\bar\lambda/\lambda_j)D_\xi\). The Fourier multiplier of
\(D_\xi\) is \(ik\) at mode \(k\) and zero at the Nyquist mode on
even grids. With \(N=0\) and \(B_0=L=1\), take
\begin{equation}\label{eq:frozen-profiles}
 \begin{aligned}
 |\mathbf B|&=1+\bar\eta u+\sum_{d=2}^3\sum_{k=0}^d b_{d,k}u^{d-k}v^k+O(r^4),\\
 (p-p_0,I,\iota-w)&=(p_2,I_2,\iota_2)q+O(q^2),\qquad p_4=I_4=0 .
 \end{aligned}
\end{equation}
All grids in Fig.~\ref{fig:frozen} use the decimals in Table~\ref{tab:frozen}.
Maxima and mean squares use the equally spaced geometric angles \(\xi_j\).

\begin{table}[htbp]
\caption{Inputs for Fig.~\ref{fig:frozen} and maximum absolute residuals
at 1024 nodes and 70-digit precision (seven significant digits).}\label{tab:frozen}
\centering\scriptsize\setlength{\tabcolsep}{5pt}
\begin{tabular}{@{}lrrr@{}}\toprule
Quantity & \(N_{\rm fp}=2\) & \(N_{\rm fp}=3\) & \(N_{\rm fp}=4\)\\\midrule
\(A\) & \(0.008333333333333333\) & \(0.003125\) & \(0.0016666666666666668\)\\
\(A_2\) & \(3.465835524160182\times10^{-5}\) & \(6.538823011130473\times10^{-6}\) & \(1.9472466928256802\times10^{-6}\)\\
\(Z_1\) & \(0.0072835946642132105\) & \(-0.002941045794109899\) & \(-0.0016129892399809917\)\\
\(Z_2\) & \(3.172849050084662\times10^{-5}\) & \(-6.3107663018730295\times10^{-6}\) & \(-1.9178745653971456\times10^{-6}\)\\
\addlinespace[2pt]
\(\bar\eta\) & \(1.1419596744943732\) & \(0.8937048433666736\) & \(0.9213674741813056\)\\
\(w\) & \(0.38441899765231285\) & \(0.3916067445064741\) & \(0.3967861181121366\)\\
\(I_2\) & \(0.3999999999979209\) & \(0.39999999999999836\) & \(0.3999999991543321\)\\
\(p_2\) & \(0.11112355333900625\) & \(0.16284769866534818\) & \(0.15351491453870902\)\\
\(\iota_2\) & \(-0.3520607472792253\) & \(-0.10468635541681708\) & \(-0.020164963003815397\)\\
\addlinespace[2pt]
\(b_{2,0}\) & \(0.6163415571109028\) & \(0.3010082430461699\) & \(0.33390151715331584\)\\
\(b_{2,1}\) & \(-2.720121746245925\times10^{-15}\) & \(-3.4120968477789496\times10^{-15}\) & \(-8.219360294965411\times10^{-15}\)\\
\(b_{2,2}\) & \(-0.038723954518348556\) & \(-0.2691365203961061\) & \(-0.25353808464934086\)\\
\(b_{3,0}\) & \(0.799886357410411\) & \(0.46428036754621543\) & \(0.40351636462059115\)\\
\(b_{3,1}\) & \(-1.4774235982472158\times10^{-14}\) & \(-2.3201815886627353\times10^{-14}\) & \(-1.9347683355629298\times10^{-13}\)\\
\(b_{3,2}\) & \(1.4973731592526587\) & \(0.2463406585159632\) & \(0.2856735016029915\)\\
\(b_{3,3}\) & \(0.0\) & \(0.0\) & \(0.0\)\\
\addlinespace[2pt]
\(h_{1}\) & \(0.06380998221464024\) & \(-0.03996635518983635\) & \(-0.042485393292709665\)\\
\(h_{2}\) & \(-0.0015632871787064045\) & \(0.000898074048019919\) & \(0.0009989886384917479\)\\
\(h_{3}\) & \(2.5439260332713315\times10^{-5}\) & \(-1.8403142961817196\times10^{-5}\) & \(-2.2932530181734744\times10^{-5}\)\\
\(h_{4}\) & \(-1.987420561478861\times10^{-7}\) & \(3.6152460257283905\times10^{-7}\) & \(5.240099397651398\times10^{-7}\)\\
\(h_{5}\) & \(-5.508272632883108\times10^{-9}\) & \(-6.92992714795275\times10^{-9}\) & \(-1.1961065047436103\times10^{-8}\)\\
\(h_{6}\) & \(3.234390976557722\times10^{-10}\) & \(1.3088257886489373\times10^{-10}\) & \(2.729618358387873\times10^{-10}\)\\
\(h_{7}\) & \(-9.94377514761437\times10^{-12}\) & \(-2.4491530354887823\times10^{-12}\) & \(-6.228951904602934\times10^{-12}\)\\
\(h_{8}\) & \(2.2452485160096164\times10^{-13}\) & \(4.5561252537644463\times10^{-14}\) & \(1.4214281779375836\times10^{-13}\)\\
\(h_{9}\) & \(-3.6795024252441125\times10^{-15}\) & \(-8.4367653381295\times10^{-16}\) & \(-3.2431215118554906\times10^{-15}\)\\
\(h_{10}\) & \(2.8173742573067996\times10^{-17}\) & \(1.590650458990621\times10^{-17}\) & \(7.285255104173054\times10^{-17}\)\\
\(h_{11}\) & \(-1.2119743911903206\times10^{-18}\) & \(-2.314757451463559\times10^{-19}\) & \(-5.608580875674926\times10^{-19}\)\\
\(h_{12}\) & \(1.5065696530637565\times10^{-18}\) & \(-5.310691551042846\times10^{-19}\) & \(-1.1038706376120469\times10^{-18}\)\\
\midrule
\(\max_j |E_2(\xi_j)|\) & \(1.627932\times10^{-4}\) & \(6.257470\times10^{-5}\) & \(2.591255\times10^{-5}\)\\
\(\max_j |E_d(\xi_j)|\) & \(1.831375\times10^{-2}\) & \(9.494090\times10^{-3}\) & \(1.304301\times10^{-2}\)\\
\(\max_j |E_a(\xi_j)|\) & \(5.532027\times10^{-3}\) & \(2.986529\times10^{-3}\) & \(2.130964\times10^{-3}\)\\
\bottomrule\end{tabular}
\end{table}

\clearpage
\section*{Declarations}

\subsection*{Formal verification in Lean 4}
A companion development in Lean 4.36.0 with Mathlib at revision
\nolinkurl{fc4f59e577feb1a4956671bc04ac18aaaf8cd842} checks the passage
from magnetohydrostatic force balance and a regular Boozer disk to
the finite-order compatibility equations and their parameter variations.
It verifies pressure-branch rigidity and the cubic cost estimates,
including Corollary~\ref{cor:pressure-total}, the large-mode asymptotics,
the vacuum bounds and explicit harmonic realizers, and the uniform
open-dense obstruction. Exact algebraic calculations, including the
Appendix~\ref{app:audit} quotient norms from the recurrence, use
certificates checked in Lean. The ancillary directory \nolinkurl{anc/lean/}
contains the sources, dependency pins, certificate generators, a theorem
index and instructions for auditing the axiom dependencies.

\subsection*{Funding}
No external funding was received for this study.

\subsection*{Competing interests}
The authors declare that they have no competing financial or non-financial interests.

\subsection*{Data and code availability}
The resonance polynomial \eqref{eq:poly}, the minimum in \eqref{eq:cost},
and the vacuum bounds \eqref{eq:single}--\eqref{eq:joint} determine the
curves in Figs.~\ref{fig:pressure} and~\ref{fig:vac}.
Appendix~\ref{app:audit} lists the values of \(H_{23}\) modulo 17 and
the ranks and quotient norms used in the finite-field arguments. For Fig.~\ref{fig:frozen},
Table~\ref{tab:frozen} lists the axis and profile coefficients together
with the residual maxima on the finest grid. The accompanying files include the full numerical tables and
programs for standalone verification by exact
algebra and interval arithmetic.

\subsection*{Author contributions}
Xinan Dai formulated the central ideas, carried out the original study
and wrote the first manuscript. He reviewed and verified the mathematics,
independent algebraic checks and text of that version.
Hanxiao Zhang independently verified the results, prepared the revised
manuscript and completed the Lean 4 formalization. He identified the
additional hypothesis used to prove the doubled-mode bound and
supplemented the analysis with a bound on the total cubic RMS variation.

\subsection*{Use of artificial intelligence}
Xinan Dai developed some of the results and prepared the original
manuscript in exchanges with GPT-6.2 Astra (OpenAI).
OpenAI Codex assisted with the Lean formalization, the analysis of the
cubic bounds, computational checks and manuscript revision.
Xinan Dai takes full responsibility for the content.

\end{document}